\documentclass[aps,prl,twocolumn,superscriptaddress]{revtex4-2}
\usepackage{graphicx}
\usepackage{amsmath}
\usepackage{amssymb}
\usepackage{colordvi}
\usepackage{mathrsfs}
\usepackage{bm}
\usepackage{verbatim}
\usepackage{dcolumn}
\usepackage{epsfig}
\usepackage{subfigure}
\usepackage[colorlinks,allcolors=blue]{hyperref}
\usepackage{ulem}
\usepackage{makecell}

\begin{document}

\title{An Electric-Field Route to Chiral Magnon Splitting in Antiferromagnetic Insulators}

\author{Songbo Li}
\affiliation{International Centre for Quantum Design of Functional Materials, and Department of Physics, University of Science and Technology of China, Hefei, Anhui 230026, China}
\affiliation{Hefei National Laboratory, University of Science and Technology of China, Hefei 230088, China}

\author{Xiaoqiang Liu}
\email{liuxiaoqiang@jnu.edu.cn}
\affiliation{Department of Physics, College of Physics and Optoelectronic Engineering, Jinan University, Guangzhou 510632, China}

\author{Zhenhua Qiao}
\email{qiao@ustc.edu.cn}
\affiliation{International Centre for Quantum Design of Functional Materials, and Department of Physics, University of Science and Technology of China, Hefei, Anhui 230026, China}
\affiliation{Hefei National Laboratory, University of Science and Technology of China, Hefei 230088, China}

\author{Qian Niu}
\affiliation{International Centre for Quantum Design of Functional Materials, and Department of Physics, University of Science and Technology of China, Hefei, Anhui 230026, China}

\begin{abstract}
Within the framework of linear response theory, we propose that applying an electric field can induce and reversibly tune chiral magnon splitting in conventional collinear antiferromagnets. From the transverse spin susceptibilities, we derive a symmetry criterion that identifies the electric-field orientations that permit chiral splitting. When the sublattice-exchanging operation reverses the field, the signed chiral splitting is odd at each wave vector. We take AB$^\prime$-stacked bilayer CrI$_3$ as an example. Density functional perturbation theory calculations show that an out-of-plane electric field induces momentum- and mode-dependent chiral splitting, which varies approximately linearly with the applied field at the weak-field regime. Near $\mathrm{K}$, the electric field separates the initially coincident right- and left-handed magnon Dirac points in both energy and momentum, and reversing the field interchanges their energies and momenta. Such electrical control of opposite-chirality magnon modes may facilitate the development of reconfigurable magnonics.
\end{abstract}

\maketitle
\textit{Introduction---.} In antiferromagnets (AFMs), collective spin excitations, known as magnons, offer a promising platform for high-speed spin-based information applications owing to their ultrafast dynamics extending into the terahertz regime and the negligible stray fields of their compensated magnetic hosts~\cite{2016-NNano-Jungwirth-Antiferromagnetic_spintronics,2018-RMP-Baltz-Antiferromagnetic_spintronics,2015-NP-Chumak-Magnon_spintronics,2010-JPD-Kruglyak-Magnonics,2021-NRM-Pirro-Coherent_magnonics}.
Moreover, collinear AFMs can host both right- and left-handed magnons, whose chirality provides an additional degree of freedom for carrying and manipulating spin information~\cite{2014-PRL-Cheng-Spin_pumping,2015-NJP-Daniels-Spin_transfer_torque,2016-SR-Cheng-Antiferromagnetic_spin_wave}.
However, the two oppositely magnetized sublattices in conventional collinear AFMs are related by spin-sublattice-exchanging symmetries~\cite{2022-PRX-Smejkal-Altermagnetism,2022-PRX-Smejkal-Research_landscape}, which protect the degeneracy of right- and left-handed magnons, thereby limiting their energy-selective manipulation.
In contrast, unconventional compensated magnets~\cite{2022-PRX-Smejkal-Altermagnetism,2022-PRX-Smejkal-Research_landscape,2022-PRX-Liu-Spin_group,2025-PRX-Hu-Spin_momentum_locking,2022-PRX-Mazin-Altermagnetism_editorial,2025-NP-Liu-Unconventional_magnetism,2024-PRL-Yuan-Brillouin_zone_center,2025-PRL-Liu-Compensated_ferrimagnetism,2020-PRB-Yuan-Spin_splitting,2019-PRB-Ahn-RuO2,2019-JPSJ-Hayami-Spin_splitting}, including altermagnets and fully compensated ferrimagnets, can lift this degeneracy between opposite-chirality magnon modes~\cite{2023-PRL-Smejkal-Chiral_magnons,2023-PRL-Gohlke-Spin_wave_symmetry,2025-Nature-Chen-Unconventional_magnons,2025-PRB-Zhang-CrSb_magnons,2025-PRB-Hoyer-Hematite_magnons,2026-PRB-Li-MnTe_magnons,2024-PRL-Liu-MnTe_magnons,2025-PRL-Sun-Hematite_splitting,2026-Science-Jost-Chiral_altermagnon,2026-Science-Faure-MnF2_altermagnetism}, offering opportunities for chirality-selective magnon manipulation.

However, chiral magnon splitting in unconventional compensated magnets is subject to stringent spin-sublattice-exchanging symmetry constraints, limiting the range of candidate materials, with only a few experimentally established examples~\cite{2024-PRL-Liu-MnTe_magnons,2025-PRL-Sun-Hematite_splitting,2026-Science-Jost-Chiral_altermagnon,2026-Science-Faure-MnF2_altermagnetism}. This limitation has motivated growing interest in inducing and controlling chiral magnon splitting in conventional AFMs~\cite{2018-RMP-Baltz-Antiferromagnetic_spintronics,2026-AM-Xu-Handed_magnon_propagation,2024-NC-Shiota-Handedness_manipulation,2026-arXiv-Xie-Chiral_splitting,2026-arXiv-Ni-Electric_switchable_magnons,2026-arXiv-Xiao-Topological_magnons}. Among possible approaches, electric fields offer a promising route to lifting the degeneracy of opposite-chirality magnon modes, yet a general first-principles relation governing their electric-field evolution is still lacking.

In this Letter, we derive a general symmetry criterion for electric-field-induced chiral magnon splitting in nonrelativistic collinear AFMs. Starting from the transverse spin susceptibilities, we show how the spin-sublattice-exchanging operation $S_{\mathcal A}=[C_2\mathord{\parallel}\mathcal A]$ relates the right- and left-handed magnon spectra at symmetry-related wave vectors and electric fields. This relation identifies the electric-field orientations that can permit chiral splitting, and predicts that, whenever $\mathcal A$ maps the field to its negative, reversing the field will reverse the signed chiral splitting at each wave vector. Using first-principles density functional perturbation theory (DFPT)~\cite{2023-PRB-Liu-DFPT_susceptibility,2026-PRB-Liu-Topological_magnons}, we explore these predictions in AB$^\prime$-stacked bilayer CrI$_3$~\cite{2017-Nature-Huang-Layer_ferromagnetism,2018-NL-Sivadas-Stacking_magnetism,2019-PRB-Jiang-Interlayer_magnetism,2018-NNano-Huang-Electrical_control,2018-NM-Jiang-Electric_field_switching}. We find that an out-of-plane electric field can induce momentum- and mode-dependent chiral splitting while preserving magnetic compensation. Near $\mathrm{K}$, the electric field separates the right- and left-handed magnon Dirac points in both energy and momentum, and reversing the field interchanges their energies and momenta.

\textit{Electric-field-induced chiral magnon splitting---.}
We consider a collinear antiferromagnetic insulator without spin–orbit coupling. The energies of right- and left-handed magnons, $\omega_{R}$ and $\omega_{L}$, are determined by the poles of the transverse spin susceptibilities $\chi_{+-}$ and $\chi_{-+}$, respectively. For a magnon wave vector $\bm q$, the retarded susceptibility $\chi_{+-}$ is given by
\begin{equation}
\chi_{+-}(\bm r,\bm r',\bm q,t)=-\frac{i}{\hbar}\theta(t)
\left\langle
[\hat n_{+}^{\bm q}(\bm r,t),\hat n_{-}^{-\bm q}(\bm r')]
\right\rangle_0,
\label{eq:full_kubo}
\end{equation}
and interchanging $+,-$ defines $\chi_{-+}$. Here $\hat O(t)=e^{i\hat{H}_0t/\hbar}\hat Oe^{-i\hat{H}_0t/\hbar}$ denotes an operator in the interaction picture and the expectation value is $\langle\hat O\rangle_0=\operatorname{Tr}(\hat{\rho}_0 \hat O)$, where $\hat{\rho}_0$ is the many-body density operator of a collinear antiferromagnetic state. The momentum-resolved transverse spin-density operators are
\begin{equation}
\hat n_{\pm}^{\bm q}(\bm r)
=\frac{1}{\sqrt{N_c}}\sum_{\bm L}
e^{-i\bm q\cdot\bm L}\hat n_\pm(\bm r+\bm L),
\end{equation}
with $\hat n_\pm(\bm r)=\hat \psi^\dagger(\bm r)(\sigma_x\pm i\sigma_y) \hat \psi(\bm r)$. Here $N_c$ and $\bm L$ are the number of magnetic unit cells and magnetic lattice translation vectors, respectively.

Collinear AFMs have a spin-sublattice-exchanging symmetry $S_{\mathcal A}=[C_2\mathord{\parallel}\mathcal A]$, where the spatial operation $\mathcal A=\{R_{\mathcal A}|\bm\tau_{\mathcal A}\}$ connects the opposite-spin sublattices and $C_2$ denotes a twofold spin rotation around an axis perpendicular to the ordered moments. The allowed $\mathcal A$ for AFMs are listed in Table~\ref{tab:chiral_protection}, while other types of operations result in altermagnetism. Since $S_{\mathcal A}\hat n_\pm^{\bm q}(\bm r)S_{\mathcal A}^{-1} =\hat n_\mp^{R_{\mathcal A}\bm q}(\mathcal A\bm r)$ and both $\hat{H}_0$ and $\hat{\rho}_0$ are invariant under $S_{\mathcal A}$, it is straightforward to find that
\begin{equation}
\chi_{+-}(\bm r,\bm r',\bm q,\omega)
=\chi_{-+}(\mathcal A\bm r,\mathcal A\bm r',R_{\mathcal A}\bm q,\omega),
\end{equation}
i.e.,
\begin{equation}
\omega_{R,s}(\bm q)=\omega_{L,s}(R_{\mathcal A}\bm q).
\label{eq:zero_field_chiral_mapping}
\end{equation}
Here, $s$ labels the magnon band. Besides, collinear AFMs also have a common symmetry $[\bar C_2\mathord{\parallel}\mathcal T]$, where $\bar C_2$ combines $C_2$ with the spin-space inversion and $\mathcal T$ denotes time-reversal in real space. This symmetry enforces magnon reciprocity within each chirality, $\omega_{R/L,s}(\bm q)=\omega_{R/L,s}(-\bm q)$~\cite{2022-PRX-Smejkal-Altermagnetism,2022-PRB-Skovhus-Antiferromagnetic_magnons}. Since $R_{\mathcal A}\bm q=\pm \bm q$ holds for each $\mathcal A$ listed in Table~\ref{tab:chiral_protection}, it follows that magnons in AFMs are chirally degenerate throughout the Brillouin zone.

\begin{table}[t]
\caption{
Electric field $\bm{\varepsilon}$ required for inducing chiral magnon splitting in collinear AFMs. The sublattice-exchanging spatial operations $\mathcal A$ considered here are translation $\tau$, inversion $P$, mirror $M_z$, and twofold rotation $C_{2z}$. In 2D, $\bm q$ lies in the $xy$ plane only. The last column lists the fields that allow chiral magnon splitting.
}
\label{tab:chiral_protection}
\centering
\footnotesize
\setlength{\tabcolsep}{2pt}
\renewcommand{\arraystretch}{1.15}
\begin{tabular}{ccccc}
\hline\hline
$\mathcal A$ & Dimension & $R_{\mathcal A}\bm q$
& $R_{\mathcal A}\bm{\varepsilon}$ & \shortstack{Field for chiral splitting}\\
\hline
$\tau$ & 3D, 2D & $\bm q$ & $\bm{\varepsilon}$ & None\\
$P$ & 3D, 2D & $-\bm q$ & $-\bm{\varepsilon}$ &
\shortstack{$\bm{\varepsilon}\neq 0$}\\
$M_z$ & 2D & $q_{\parallel}$ & $(\varepsilon_{\parallel},-\varepsilon_{\perp})$ &
\shortstack{$\varepsilon_{\perp}\neq 0$}\\
$C_{2z}$ & 2D & $-q_{\parallel}$ & $(-\varepsilon_{\parallel},\varepsilon_{\perp})$ &
\shortstack{$\varepsilon_{\parallel}\neq 0$}\\
\hline\hline
\end{tabular}
\end{table}

The preceding analysis thus identifies a route to chiral magnon splitting via breaking the sublattice-exchanging symmetry by an applied electric field. Deriving the relation between opposite-chirality magnons in an applied electric field is highly nontrivial, and we present the details below. We begin with the Hamiltonian in the presence of a spatially homogeneous electric field, $H_{\bm{\varepsilon}}=H_0+e\bm{\varepsilon}\cdot \sum_i \hat{\bm r}_i$, and the corresponding many-body density operator $\hat{\rho}_{\bm{\varepsilon}}$. Under a magnetic lattice translation $T_{\bm L}$, the Hamiltonian transforms as
\begin{equation}
	T_{\bm L}H_{\bm{\varepsilon}}T_{\bm L}^{-1}
	=H_{\bm{\varepsilon}}-e\bm{\varepsilon}\cdot\bm L\hat N,
\label{eq:translated_hamiltonian}
\end{equation}
where $\hat N$ is the total particle-number operator. Although $H_{\bm{\varepsilon}}$ is no longer lattice periodic, the additional term in Eq.~\eqref{eq:translated_hamiltonian} is a scalar for a system with a fixed particle number and therefore drops out of the equation of motion for the many-body density operator. The translated density operator thus satisfies
\begin{equation}
 i\hbar\partial_t(T_{\bm L}\hat{\rho}_{\bm{\varepsilon}}T_{\bm L}^{-1})
 =[H_{\bm{\varepsilon}},T_{\bm L}\hat{\rho}_{\bm{\varepsilon}}T_{\bm L}^{-1}].
\end{equation}
Consequently, if the electric field is switched on at $t=0$ and the electrons are initially in a periodic state $\hat{\rho}_0$, the many-body density operator retains its lattice periodicity~\cite{2004-PRB-Souza-Polarization_dynamics},
\begin{equation}
	T_{\bm L}\hat{\rho}_{\bm{\varepsilon}}T_{\bm L}^{-1}
	=\hat{\rho}_{\bm{\varepsilon}}.
\label{eq:density_periodicity}
\end{equation}
We further assume that the electric field is switched on slowly to prepare a long-lived polarized state, with negligible Zener tunneling over the response time scale~\cite{2002-PRL-Souza-Finite_electric_fields,2004-PRB-Souza-Polarization_dynamics}. Once the field reaches its final constant value, the density operator can be treated to be approximately stationary,
\begin{equation}
	i\hbar\partial_t\hat{\rho}_{\bm{\varepsilon}}
	=[H_{\bm{\varepsilon}},\hat{\rho}_{\bm{\varepsilon}}]
	\simeq 0.
\label{eq:density_stationarity}
\end{equation}
Under these conditions, the transverse spin susceptibility is given by
\begin{equation}
\chi_{+-}(\bm r,\bm r',\bm q,t;\bm{\varepsilon})=-\frac{i}{\hbar}\theta(t)
\langle
[\hat n_{+,\bm{\varepsilon}}^{\bm q}(\bm r,t),\hat n_{-}^{-\bm q}(\bm r')]
\rangle_{\bm{\varepsilon}},
\label{eq:suscep_field}
\end{equation}
where the interaction-picture operator is now generated by $H_{\bm{\varepsilon}}$ and the expectation value is evaluated with $\hat{\rho}_{\bm{\varepsilon}}$.

We next examine how the constraints imposed by $S_{\mathcal A}$ change under the applied electric field. Under $S_{\mathcal A}$, the finite-field Hamiltonian is transformed as
\begin{equation}
S_{\mathcal A}H_{\bm{\varepsilon}}S_{\mathcal A}^{-1}
=H_{\bm{\varepsilon}'}-e\bm{\varepsilon}'\cdot\bm\tau_{\mathcal A}\hat N,
\label{eq:field_mapping}
\end{equation}
where $\bm{\varepsilon}'=R_{\mathcal A}\bm{\varepsilon}$. Since $[\hat{\rho}_{\bm{\varepsilon}},\hat N]=0$, the transformed density operator obeys
\begin{equation}
i\hbar\partial_t(S_{\mathcal A}\hat{\rho}_{\bm{\varepsilon}}S_{\mathcal A}^{-1})=[H_{\bm{\varepsilon}'},S_{\mathcal A}\hat{\rho}_{\bm{\varepsilon}}S_{\mathcal A}^{-1}].
\end{equation}
The invariance of the initial state under $S_{\mathcal A}$, i.e., $S_{\mathcal A}\hat{\rho}_0S_{\mathcal A}^{-1}=\hat{\rho}_0$, then implies that
\begin{equation}
	\hat{\rho}_{\bm{\varepsilon}'}
	=S_{\mathcal A}\hat{\rho}_{\bm{\varepsilon}}
	S_{\mathcal A}^{-1}.
\label{eq:density_mapping}
\end{equation}
Moreover, the commutation relation $[\hat N,\hat n_\pm]=0$ ensures that the energy offset in Eq.~\eqref{eq:field_mapping} does not affect the spin-density dynamics, yielding
\begin{equation}
S_{\mathcal A}\hat n_{\pm,\bm{\varepsilon}}^{\bm q}(\bm r,t)S_{\mathcal A}^{-1}
=\hat n_{\mp,\bm{\varepsilon}'}^{R_{\mathcal A}\bm q}(\mathcal A\bm r,t).
\end{equation}
Applying these transformations to Eq.~\eqref{eq:suscep_field} and taking the Fourier transform with respect to time, we obtain
\begin{equation}
\chi_{+-}(\bm r,\bm r',\bm q,\omega;\bm{\varepsilon})
=\chi_{-+}(\mathcal A\bm r,\mathcal A\bm r',R_{\mathcal A}\bm q,\omega;R_{\mathcal A}\bm{\varepsilon}).
\label{eq:full_response_mapping}
\end{equation}
The corresponding magnon poles then satisfy
\begin{equation}
\omega_{R,s}(\bm q;\bm{\varepsilon})
=\omega_{L,s}(R_{\mathcal A}\bm q;R_{\mathcal A}\bm{\varepsilon}).
\label{eq:general_magnon_symmetry}
\end{equation}
Obviously, a chiral splitting is symmetry-allowed only if $R_{\mathcal A}\bm{\varepsilon}\neq\bm{\varepsilon}$. Therefore, an arbitrary electric field can lift the chiral magnon degeneracy in $P$-type AFMs, whereas the $\tau$-type protection remains intact. In two-dimensional $M_z$($C_{2z}$)-type AFMs, inducing chiral magnon splitting requires an electric field with a nonzero out-of-plane (in-plane)  component.

Especially, for the electric field satisfying $R_{\mathcal A}\bm{\varepsilon}=-\bm{\varepsilon}$, combining Eq.~\eqref{eq:general_magnon_symmetry} with the magnon reciprocity enforced by $[\bar C_2\mathord{\parallel}\mathcal T]$ gives
\begin{equation}
	\omega_{R,s}(\bm q;\bm{\varepsilon})=\omega_{L,s}(\bm q;-\bm{\varepsilon}).
	\label{eq:field reversal}
\end{equation}
The signed chiral splitting $\Delta\omega_s=\omega_{R,s}-\omega_{L,s}$ therefore changes sign under field reversal
\begin{equation}
	\Delta\omega_s(\bm q;\bm{\varepsilon})
	=-\Delta\omega_s(\bm q;-\bm{\varepsilon})
	=\alpha_s(\bm q)\varepsilon+\mathcal O(\varepsilon^3).
\end{equation}

\begin{figure}[t]
	\centering
	\includegraphics[width=\columnwidth]{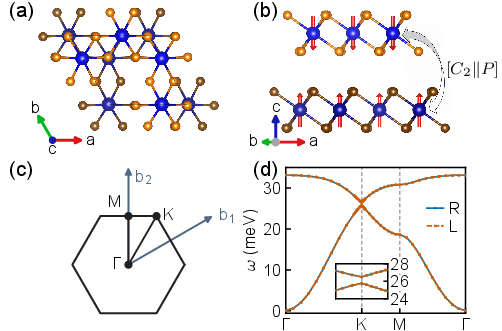}
	\caption{AB$^\prime$-stacked bilayer CrI$_3$ at zero electric field.
		(a,b) Top and side views of the AB$^\prime$-stacked bilayer CrI$_3$. In (b), magnetic moments of Cr are denoted by the red arrows, and the spin-sublattice-exchanging symmetry is illustrated.
		For clarity, Cr and I atoms are shown in blue and orange in the top layer and in dark blue and brown in the bottom layer.
		(c) Brillouin zone and the high-symmetry path $\Gamma$--K--M--$\Gamma$.
		(d) DFPT magnon dispersions for right-handed (R) and left-handed (L) modes. The inset enlarges the region near K.
	}
	\label{fig:zero_field}
\end{figure}

\textit{First-principles realization---.}
We next examine this mechanism by using first principles calculations. Here we consider a two-dimensional system with an out-of-plane electric field, and use  bilayer CrI$_3$ as a representative example. This geometry preserves in-plane lattice periodicity and allows us to calculate magnon excitations using the current DFPT implementations~\cite{2023-PRB-Liu-DFPT_susceptibility,2026-PRB-Liu-Topological_magnons}. Extending the implementations to arbitrary electric-field orientations requires further development. CrI$_3$ is a layered van der Waals crystal that exhibits intrinsic ferromagnetism down to the monolayer limit~\cite{2017-Nature-Huang-Layer_ferromagnetism}. For bilayer system, previous studies reported a preference for AB$^\prime$ stacking with an interlayer antiferromagnetic configuration~\cite{2018-NL-Sivadas-Stacking_magnetism,2019-PRB-Jiang-Interlayer_magnetism}, as illustrated in Figs.~\ref{fig:zero_field}(a) and~\ref{fig:zero_field}(b). By contrast, the AA and AB stackings favor interlayer-ferromagnetic order throughout the field range considered (see the Supplemental Material~\cite{SM}). We therefore focus on the AB$^\prime$-stacked bilayer.

The ground-state calculations are conducted using the projector-augmented-wave method~\cite{1994-PRB-Blochl-PAW,1999-PRB-Kresse-PAW} as implemented in VASP~\cite{1996-CMS-Kresse-Plane_wave_calculations,1996-PRB-Kresse-Iterative_schemes}. The magnon excitations are calculated using our recently developed approach based on DFPT~\cite{2026-PRB-Liu-Topological_magnons,2023-PRB-Liu-DFPT_susceptibility}, which can resolve energy differences as small as $0.1\,\mathrm{meV}$. The local spin-density approximation is used for the exchange-correlation functional and the DFT + $U$ method \cite{Dudarev1998LSDAU} is applied with $U_{\mathrm{eff}} = 2.8$ eV on the Cr $3d$ orbitals \cite{2019-PRB-Jiang-Interlayer_magnetism}. A plane-wave energy cutoff of 400 eV and a $\Gamma$-centered $5 \times 5 \times 1$ $k$-point mesh are employed, with an electronic convergence threshold of $10^{-8}$ eV. In finite-field calculations, a dipole correction is applied to eliminate artificial electrostatic interactions between periodic images of the slab \cite{Neugebauer1992Dipole}, with the reference plane placed at the center of the supercell. In all calculations, the experimental in-plane lattice constants of bulk CrI$_3$, $a=b=6.867~\text{\AA}$, are adopted~\cite{2015-CM-McGuire-CrI3_structure} and spin–orbit coupling is ignored. The selected high-symmetry path $\Gamma$--K--M--$\Gamma$ is illustrated in Fig.~\ref{fig:zero_field}(c).

\begin{figure}[t]
\centering
\includegraphics[width=\columnwidth]{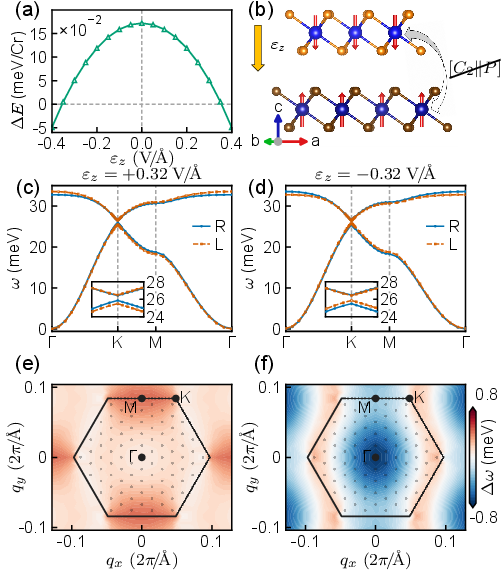}
\caption{Electric-field control of chiral magnon splitting in AB$^\prime$-stacked bilayer CrI$_3$.
(a) Energy difference per Cr atom, $\Delta E=E_{\mathrm{FM}}-E_{\mathrm{AFM}}$, as a function of the out-of-plane field $\varepsilon_z$. FM and AFM denote interlayer ferromagnetic and antiferromagnetic configurations, respectively.
(b) AB$^\prime$-stacked bilayer CrI$_3$ at finite $\varepsilon_z$. The crossed-out label indicates the spin-sublattice-exchanging symmetry broken by the electric field.
(c,d) DFPT magnon dispersions for right-handed (R) and left-handed (L) modes at $\varepsilon_z=+0.32$ and $-0.32\,\mathrm{V/\mathring{A}}$, respectively.
(e,f) Chiral magnon splitting $\Delta\omega$ across the first Brillouin zone at $\varepsilon_z=+0.32\,\mathrm{V/\mathring{A}}$ for the acoustic (e) and optical (f) bands.
}
\label{fig:field_control}
\end{figure}

\begin{figure}[t]
\centering
\includegraphics[width=\columnwidth]
{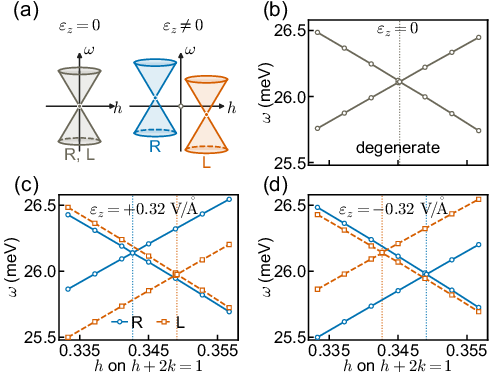}
\caption{Electric-field evolution of the chiral magnon Dirac cones near K in AB$^\prime$-stacked bilayer CrI$_3$. (a) Schematic of the right- and left-handed Dirac cones, which coincide at zero electric field and separate in both energy and momentum at finite electric field.
(b–d) DFPT magnon dispersions along the mirror-invariant line $h+2k=1$ at $\varepsilon_z=0$, $+0.32$, and $-0.32\,\mathrm{V/\mathring{A}}$, respectively. Blue circles (orange squares) denote right-handed (left-handed) magnons, while gray circles indicate the degenerate modes at zero electric field. Vertical dotted lines mark the Dirac-point positions.
}
\label{fig:dirac_cones}
\end{figure}

Figure~\ref{fig:zero_field}(d) shows the magnon dispersions of AB$^\prime$-stacked bilayer CrI$_3$ at zero electric field. The right- and left-handed magnon bands are degenerate throughout the Brillouin zone. As demonstrated theoretically in the preceding section, this degeneracy is enforced by magnon reciprocity and the spin-sublattice-exchanging symmetry $[C_2\mathord{\parallel}P]$ that relates the two oppositely magnetized layers [see Fig.~\ref{fig:zero_field}(b)]. The acoustic modes of both chiralities are gapless at $\Gamma$, as expected from the spontaneous breaking of continuous spin-rotation symmetry in the absence of spin–orbit coupling. Notably, the acoustic and optical bands of each chirality are separated at K. Nevertheless, the Dirac point persists and is shifted slightly away from K, which can be seen in Fig.~\ref{fig:dirac_cones}.

We next apply an out-of-plane electric field $\varepsilon_z$ to break $[C_2\mathord{\parallel}P]$. Figure~\ref{fig:field_control}(a) shows the field dependence of the energy difference between interlayer ferromagnetic and antiferromagnetic configurations, $\Delta E=E_{\mathrm{FM}}-E_{\mathrm{AFM}}$. At zero electric field, the interlayer ferromagnetic state lies $0.17\,\mathrm{meV}$/Cr above the antiferromagnetic state. The energy difference $\Delta E$ is nearly even in $\varepsilon_z$ and decreases with increasing $|\varepsilon_z|$, changing sign at $|\varepsilon_z|\simeq0.35\,\mathrm{V/\mathring{A}}$. Below this critical field, the two layers retain their antiparallel alignment and the net magnetization remains zero, as shown in Fig.~\ref{fig:field_control}(b).

\begin{figure}[t]
\centering
\includegraphics[width=\columnwidth]{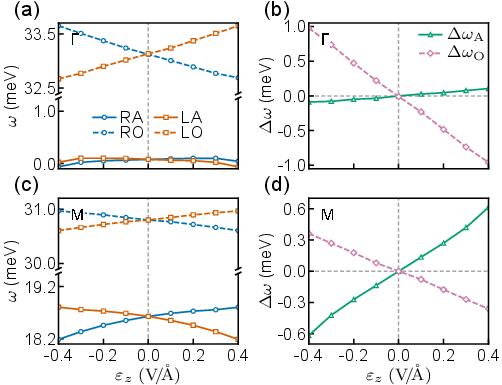}
\caption{Electric-field dependence of chiral magnon splitting in AB$^\prime$-stacked bilayer CrI$_3$.
(a,c) Energies of right-handed (R) and left-handed (L) magnons for the acoustic (A) and optical (O) bands at $\Gamma$ and $\mathrm{M}$, respectively.
(b,d) Corresponding signed splitting $\Delta\omega_{s}=\omega_{R,s}-\omega_{L,s}$ at $\Gamma$ and $\mathrm{M}$, respectively. $s$ denotes the acoustic or optical band.
}
\label{fig:splitting_trend}
\end{figure}

Figures~\ref{fig:field_control}(c) and~\ref{fig:field_control}(d) show the magnon dispersions at $\varepsilon_z=+0.32$ and $-0.32\,\mathrm{V/\mathring{A}}$, respectively. From symmetry analysis, the degeneracy between right- and left-handed magnons is lifted by applying out-of-plane electric field. Reversing $\varepsilon_z$ interchanges the energies of the two chiralities at each $\bm q$, in agreement with Eq.~\eqref{eq:field reversal}. Figures~\ref{fig:field_control}(e) and~\ref{fig:field_control}(f) further show the signed chiral splitting $\Delta\omega_s(\bm q,\varepsilon_z)$ across the Brillouin zone at $\varepsilon_z=+0.32\,\mathrm{V/\mathring{A}}$. The chiral splitting extends throughout the Brillouin zone, apart from accidental degeneracies. By contrast, chiral magnons in altermagnets remain degenerate at certain wave vectors, most notably at $\Gamma$. In AB$^\prime$-stacked bilayer CrI$_3$, the induced maximum chiral splitting occurs at $\mathrm{M}$ ($\Gamma$) for acoustic (optical) mode. The strong dependence of the splitting on momentum and mode reflects the distinct responses of the magnon modes to the layer inequivalence induced by electric field.

To quantify the field dependence of the chiral splitting, we further evaluate the magnon energies and the signed chiral splitting $\Delta\omega_{s}$ as functions of electric field at $\Gamma$ and $\mathrm{M}$, as shown in Fig.~\ref{fig:splitting_trend}. At $\Gamma$ point, the two acoustic magnon modes are expected to be degenerate Goldstone modes with zero energy. Their calculated energies and the corresponding chiral splitting are all below $0.1$ meV, within the numerical accuracy of our calculations. Overall, the energy curves for magnons of opposite chiralities are symmetric about $\varepsilon_z=0\,\mathrm{V/\mathring{A}}$, and the signed chiral splitting $\Delta\omega_{s}$ is an odd function of the electric field $\varepsilon_z$, being consistent with $\Delta\omega_{s}(\mathbf q,\varepsilon_z)=-\Delta\omega_{s}(\mathbf q,-\varepsilon_z)$. All splittings vanish at zero electric field and vary approximately linearly with $\varepsilon_z$ at weak fields. Deviations from linearity become noticeable at stronger fields, reflecting higher-order contributions allowed by symmetry. These features are enforced by the spin-sublattice-exchanging operation $[C_2\mathord{\parallel}P]$, relating the configurations at opposite electric fields, though $[C_2\mathord{\parallel}P]$ is no longer a preserved symmetry at finite electric field.

Finally, we examine how an applied electric field affects the chiral magnon Dirac cones near $\mathrm{K}$. At zero electric field, the acoustic and optical bands are separated by $0.73\,\mathrm{meV}$ at $\mathrm{K}$ but cross slightly away from $\mathrm{K}$ due to the breaking of threefold rotational symmetry $C_{3z}$ by the AB$^\prime$ stacking. A similar result has been reported for bulk CrI$_3$ \cite{2023-PRB-Gorni-Spin_excitation}. Indeed, the remaining mirror symmetry confines the crossing to the mirror-invariant line $h+2k=1$, where $h$ and $k$ are the fractional coordinates of the magnon wave vector $\mathbf q=h\mathbf b_1+k\mathbf b_2$ on the in-plane reciprocal basis $(\mathbf b_1,\mathbf b_2)$. Our DFPT calculations confirm that the right- and left-handed magnon Dirac points coincide at $(h,k)=(0.3452,0.3274)$ and share the same energy $\omega_0=26.11\,\mathrm{meV}$, as shown in Fig.~\ref{fig:dirac_cones}(b). At $\varepsilon_z=+0.32\,\mathrm{V/\mathring{A}}$, the two Dirac points shift to $h_{\mathrm R}\simeq0.3427$ and $h_{\mathrm L}\simeq0.3491$, with energies of $26.14$ and $25.98\,\mathrm{meV}$, respectively, yielding an energy separation of approximately $0.16\,\mathrm{meV}$, as displayed in Fig.~\ref{fig:dirac_cones}(c). Reversing the electric field reverses their energy ordering and interchanges their positions in momentum space [Fig.~\ref{fig:dirac_cones}(d)]. The linear dispersions near the crossings support their Dirac character. These results demonstrate reversible electrical control of both energies and momenta of the chiral magnon Dirac points, as illustrated in Fig.~\ref{fig:dirac_cones}(a).

\textit{Conclusions---.}
In summary, the spin-sublattice-exchanging symmetry of a nonrelativistic collinear antiferromagnetic insulator at zero field constrains which electric-field orientations can permit chiral magnon splitting. A uniform electric field applied in any direction can induce chiral magnon splitting in $P$-type AFMs, whereas the chiral degeneracy in $\tau$-type AFMs remains protected under any uniform field. In two dimensions, inducing chiral magnon splitting requires a nonzero out-of-plane electric-field component in $M_z$-type AFMs and a nonzero in-plane component in $C_{2z}$-type AFMs. If the spin-sublattice-exchanging operation reverses the electric field, the signed chiral splitting is odd under field reversal at each wave vector. Our DFPT calculations illustrate the inversion-protected case in a concrete AB$^\prime$-stacked bilayer CrI$_3$. An out-of-plane electric field induces momentum- and mode-dependent chiral splitting that varies approximately linearly with the applied field in the weak-field regime. Near $K$, the electric field separates the initially coincident right- and left-handed magnon Dirac points in both energy and momentum, and reversing the field interchanges their energies and momenta. These findings identify an electric-field route to reversible control of chiral magnon spectra in conventional collinear AFMs.

\begin{acknowledgments}
\textit{Acknowledgments---.} This work was supported by the National Key R\&D Program of China (Grant No. 2024YFA1408103), the National Natural Science Foundation of China (Grant Nos. 12474158, 12234017, 12488101, and 12404288), the Quantum Science and Technology-National Science and Technology Major Project (Grant No. 2021ZD0302801). We also thank the Supercomputing Center of University of Science and Technology of China for providing high-performance computing resources.
\end{acknowledgments}

\end{document}